\documentclass[%
 reprint,
 amsmath,amssymb,
 aps,
prd,
]{revtex4-2}

\usepackage[utf8]{inputenc}
\usepackage{amsmath,amssymb}
\usepackage{mdframed}
\usepackage{graphicx}
\usepackage{wasysym}
\usepackage{orcidlink}
\usepackage{color}   
\usepackage{hyperref}
\hypersetup{
    colorlinks=true,
    linktoc=all,
    linkcolor=blue,
}

\newcommand{\beq}{\begin{equation}}
\newcommand{\eeq}{\end{equation}}

\begin{document}

\title{Predicting the lunar seismic background from meteoroid impacts and its influence on LGWA detection horizons}

\author{Han Yan\,\orcidlink{0000-0003-1320-5243}}
\email{yanhanphy@pku.edu.cn, hyan.phy@gmail.com}
\affiliation{Department of Astronomy, School of Physics, Peking University, 100871 Beijing, China}
\affiliation{Kavli Institute for Astronomy and Astrophysics, Peking University, 100871 Beijing, China}
\affiliation{Gran Sasso Science Institute (GSSI), I-67100 L'Aquila, Italy}

\author{Tomislav Andric\,\orcidlink{0000-0002-9277-9773}}
\email{tomislav.andric@gssi.it}
\affiliation{Gran Sasso Science Institute (GSSI), I-67100 L'Aquila, Italy}
\affiliation{INFN, Laboratori Nazionali del Gran Sasso, I-67100 Assergi, Italy}

\author{Jan Harms\,\orcidlink{0000-0002-7332-9806}}
\affiliation{Gran Sasso Science Institute (GSSI), I-67100 L'Aquila, Italy}
\affiliation{INFN, Laboratori Nazionali del Gran Sasso, I-67100 Assergi, Italy}

\author{Manuel Arca Sedda}
\affiliation{Gran Sasso Science Institute (GSSI), I-67100 L'Aquila, Italy}
\affiliation{INFN, Laboratori Nazionali del Gran Sasso, I-67100 Assergi, Italy}
\affiliation{INAF - Osservatorio Astronomico di Roma, I-00040 Monte Porzio Catone (Rome), Italy}

\date{\today}

\begin{abstract}
Lunar seismometers are a promising platform for gravitational-wave (GW) detection in the decihertz (dHz) band. However, the persistent seismic background from micro-meteoroid impacts is poorly investigated, and it might become one limitation for GW detection. The lunar seismic wavefield at dHz is strongly influenced by scattering and small-scale structure, which makes the numerical approach complicated and time-consuming. In this work, we propose an alternative way: instead of computing the details of the seismic response, we compare the impact-induced surface pressure with the effective surface stress $\mu h$ contributed by GW-elastic coupling. We model the impacts as a shot-noise process with the Gr\"un-based meteoroid flux and remove the rare massive impacts that can be identified individually. For different benchmark scenarios, the equivalent strain noise is flat over the dHz band and ranges from $1.6\times10^{-23}$ to $7.9\times10^{-21}\,\mathrm{Hz^{-1/2}}$. Even in the most pessimistic scenario, an equal-mass binary black hole inspiral of total mass $2000\,M_\odot$ can be observed out to a redshift of $z \simeq 2$. We find that the background reduces the LGWA horizon for intermediate-mass-ratio inspirals and equal-mass binary black holes appreciably only in the most pessimistic scenario. We also discuss the dependence of our results on the momentum transfer, surface shear modulus, and the notching timescale.
\end{abstract}

\maketitle

\section{Introduction}
\label{sec:intro}

The frequency band between $0.1\mathrm{~Hz}$ and $1\mathrm{~Hz}$, often referred to as the decihertz (dHz) window, represents a critical frontier in gravitational-wave (GW) astronomy \cite{2020CQGra..37u5011A}, bridging the gap between space-based laser interferometers operating in the millihertz regime \cite{2024arXiv240207571C,2016CQGra..33c5010L,2021PTEP.2021eA108L} and terrestrial detectors sensitive above a few hertz \cite{Capote2025,AdvVirgo2015,KAGRA2021,ET2020,CE2021}. Opening this band will enable the observation of intermediate-mass black hole (IMBH) binaries, Galactic white-dwarf binaries, stellar-mass compact binaries months to years prior to their entry into ground-based bands, and potential cosmological stochastic backgrounds \cite{Ajith2024}. On Earth, however, achieving useful sensitivity below $\sim 1\mathrm{~Hz}$ is severely impeded by oceanic microseisms, atmospheric fluctuations, and the associated terrestrial Newtonian noise. Consequently, the Moon has attracted growing interest as a natural, ultra-quiet platform for decihertz GW detection \cite{BrEA2023,2023SCPMA..6609513L}. In particular, the proposed Lunar Gravitational-Wave Antenna (LGWA) aims to detect GWs in the millihertz-to-decihertz band by monitoring the elastic vibrations of the lunar body with a deployed array of high-sensitivity cryogenic seismometers \cite{HaEA2021a,Heijningen_2023}.

Because the Moon lacks an atmosphere, oceans, and active plate tectonics, its ambient seismic environment is several orders of magnitude quieter than that of the Earth \cite{Latham1970,Lognonne2009,Coughlin_2014}. Nevertheless, the lunar surface is directly exposed to a continuous influx of interplanetary meteoroids. While rare impacts of massive meteoroids alongside deep tidal moonquakes, shallow tectonic moonquakes, and diurnal thermal moonquakes produce discrete seismic transients that can be identified and excised in time via data pre-processing, the continuous impact of smaller meteoroids generates a persistent stochastic seismic background. This effect is compounded by the acoustic properties of the lunar near-surface: a thick, porous, and heavily fractured megaregolith and regolith layer that strongly scatters seismic waves and possesses an exceptionally high seismic quality factor, resulting in signal codas lasting an hour or longer \cite{Latham1970,Lognonne2009,2022JGRE..12707222Z,zhang2026lunarfractures}. Consequently, impacts occurring at sub-hourly intervals overlap in time and superpose into a stationary background noise floor \cite{Lognonne2009}. Assessing whether this unresolvable meteoroid impact background limits the astrophysical reach of LGWA is therefore a central question for mission design and sensitivity forecasting \cite{seismic_moon_PRL,Cozzumbo2024}.

A direct, first-principles calculation of the surface displacement power spectral density (PSD) induced by global micro-meteoroid impacts is formidable. In the decihertz band, seismic wavelengths range from a few hundred meters at 1\,Hz to about 10\,km at 0.1\,Hz, corresponding to spherical-harmonic degrees $\ell \sim 10^{3}\text{--}10^{5}$. Evaluating the displacement response at these scales requires either summing a vast number of high-degree normal modes or performing computationally intensive three-dimensional numerical wave-propagation simulations \cite{10.1111/j.1365-246X.2011.05170.x,Wojcicka2020,Rajsic2023,2024PSJ.....5..246N,Zhang2022Dichotomy}. Moreover, as discussed in Appendix~\ref{app:angular}, converting the impact forcing into a local displacement spectrum requires convolving the random point-source excitations with the Moon's elastic Green's functions, which depend sensitively on poorly constrained small-scale regolith heterogeneity, local phase velocities, and intrinsic attenuation.

In this work, we pursue an alternative, weakly structure-dependent approach that circumvents the uncertainties of full wavefield propagation by comparing the GW excitation and the meteoroid background directly at the level of effective surface traction (stress). As originally demonstrated by Dyson \cite{Dys1969} and later extended to stratified and laterally heterogeneous planetary models \cite{Ben1983,2019PhRvD.100d4048M,HaEA2021a,PhysRevD.109.064092,2024PhRvD.110f4025B}, a passing GW of strain $h$ couples to an elastic body primarily at boundaries and internal interfaces across which the shear modulus $\mu$ varies, exerting an effective driving traction of order $\mu h$ at the surface. Conversely, modeling the sporadic meteoroid influx as a filtered Poisson (shot-noise) process \cite{HaEA2021a}, the momentum transferred by individual impacts generates a global surface-averaged normal pressure with PSD $S_p(f)$. Dividing the resulting stress amplitude spectral density $\sqrt{S_p(f)}$ by a representative shear modulus $\mu$ of the upper crust defines an equivalent meteoroid strain noise $h_{\rm m}(f) \equiv \sqrt{S_p(f)}/\mu$, enabling a direct signal-to-noise ratio (SNR) comparison against astrophysical GW signals without requiring explicit evaluation of the lunar Green's functions.

To ensure that this traction-level assessment is quantitatively reasonable, we perform a systematic synthesis of the observational and physical constraints governing each input parameter:
\begin{enumerate}
    \item \textit{Meteoroid flux and impact kinematics:} We evaluate the mass moment of the impact flux using the standard Gr\"un interplanetary flux model \cite{Grun1985}, cross-checked against four decades of independent radar, optical, spaceborne, and lunar impact-flash measurements \cite{Halliday1989,Love1993,Bland2006,Drolshagen2008,Suggs2014,Koschny2017,Evatt2020,Colas2020,Barghini2024}, together with bias-corrected meteoroid velocity distributions \cite{Jenniskens1994,Hunt2004,Moorhead2017,Pokorny2019,Drolshagen2020,Moorhead2020}.
    \item \textit{High-mass cutoff and stationarity:} Because the squared-mass integral of the Gr\"un flux diverges in the large-mass limit, we introduce a self-consistent maximum mass cutoff $m_{\rm max}$ defined by an observation (or event-notching) timescale $T$, such that rare, massive impacts occurring less frequently than $1/T$ over the lunar surface are treated as individually identifiable transients rather than part of the stationary background (see ``\textbf{cutoff mass and observation time}'' part in Sec.~\ref{sec:param}).
    \item \textit{Momentum transfer, pulse duration, and crustal shear modulus:} We clarify the distinction between the momentum-transfer factor $\alpha$ entering the surface traction and the seismic energy conversion efficiency $\varepsilon$ reported across impact experiments and simulations \cite{McGarr1969,Latham1970,Lognonne2009,Gudkova2011,Yasui2015,Gudkova2015,Wojcicka2020,Rajsic2021,Rajsic2023}. We also compile constraints on the impact source duration $\tau$ \cite{Melosh1989,Gudkova2011,Yasui2015,Guldemeister2017,Schmerr2019} and select representative values of the effective crustal shear modulus $\mu$ motivated by global lunar seismic inversions and recent decihertz GW response studies \cite{Coughlin_2014,2019SSRv..215...50G,2024PhRvD.110f4025B,2026PhRvL.137b1408Z}.
\end{enumerate}
By bracketing these uncertainties across three benchmark scenarios (Low, Medium, and High noise), we derive closed-form scaling relations for the equivalent strain noise $h_{\rm m}$ and evaluate the resulting detection horizon for several kinds of decihertz GW sources.

The remainder of this paper is organized as follows. In Sec.~\ref{sec:dyson}, we briefly review Dyson's boundary-traction formulation of the GW-elastic interaction and summarize recent advances in modeling the lunar GW response. In Sec.~\ref{sec:meteoriod_background}, we present the shot-noise theory of the meteoroid-induced surface pressure spectrum, justify our parameter selections across the three benchmark scenarios, and quantify the impact on the LGWA horizon redshift for intermediate-mass-ratio inspirals and equal-mass binary black holes. In Sec.~\ref{sec:discussion}, we discuss the limitations of the approach and conclude. In Appendix~\ref{app:angular}, we formulate the full spherical-harmonic multipole decomposition of the impact forcing, proving that the total lunar surface area uniquely defines the averaged pressure spectrum and quantifying finite-source size corrections at high angular degrees.

\section{Gravitational-wave response of an elastic body: Dyson's boundary traction}
\label{sec:dyson}

The foundational framework for evaluating the dynamical response of an elastic body to a passing gravitational wave in the hertz and sub-hertz regime was established by Dyson \cite{Dys1969}. In linearized general relativity, a weak plane GW of angular frequency $\omega$ and strain tensor $h_{ij}(\mathbf{x},t)$ (spatial components, taken in the transverse-traceless gauge) couples to an inhomogeneous isotropic elastic medium of density $\rho$, Lam\'e parameter $\lambda$, and shear modulus $\mu$ through an effective volumetric force density $f_i^{\rm GW} = \partial_j (\mu h_{ij})$. This formula was later interpreted as either an effective interaction Lagrangian \cite{2024JCAP...07..028B} or a gauge effect \cite{Har2019,PhysRevD.109.064092}. The resulting equation of motion for the elastic displacement field $\mathbf{u}(\mathbf{x},t)$ reads
\begin{equation}
  \rho \frac{\partial^2 u_i}{\partial t^2} - \frac{\partial \sigma_{ij}}{\partial x_j} = \frac{\partial}{\partial x_j}\left(\mu h_{ij}\right) = \mu \frac{\partial h_{ij}}{\partial x_j} + h_{ij}\frac{\partial \mu}{\partial x_j},
  \label{eq:dyson_eom}
\end{equation}
where $\sigma_{ij} = \lambda (\nabla\cdot\mathbf{u})\delta_{ij} + \mu(\partial_i u_j + \partial_j u_i)$ is the classical elastic stress tensor.

A key insight of Dyson's analysis is the hierarchy between the GW propagation speed $c$ and the seismic shear-wave velocity $v_s = \sqrt{\mu/\rho} \ll c$. Within any homogeneous region where $\nabla\mu = 0$, the volumetric force in Eq.~\eqref{eq:dyson_eom} depends solely on the spatial gradients of the GW field, $|\nabla h_{ij}| \sim (\omega/c)|h_{ij}|$. By contrast, the elastic restoring forces scale with the seismic wavenumber $k^{\rm s} = \omega/v_s \gg \omega/c$. Consequently, bulk volumetric driving inside a homogeneous medium is suppressed by $\mathcal{O}(v_s/c) \sim 10^{-5}$, and the GW excitation is dominated by the second term on the right-hand side of Eq.~\eqref{eq:dyson_eom}, which localizes at boundaries and internal discontinuities where $\mu$ changes abruptly.

For a flat, homogeneous elastic half-space occupying $z \le 0$ with a traction-free surface at $z = 0$, $\mu(\mathbf{x}) = \mu\Theta(-z)$, integrating Eq.~\eqref{eq:dyson_eom} across the boundary reduces the GW interaction strictly to a surface boundary-value problem. Specifically, the vanishing of the total surface traction at $z = 0$, $\left(\sigma_{iz} + \mu h_{iz}\right)|_{z=0} = 0$, implies that the GW acts on the free surface as an effective driving stress. Considering a shear component in the $x$--$z$ plane, this effective GW surface stress is
\begin{equation}
  \sigma_{xz}^{\rm GW} = -\mu h_{xz},
  \label{eq:surfacestress}
\end{equation}
which must be balanced by the elastic shear stress $\sigma_{xz}|_{z=0} = \mu (\partial_z u_x + \partial_x u_z)|_{z=0}$ generated by the induced seismic wave. The overall sign is a matter of convention and drops out below, where only the magnitude $|\mu h|$ is compared with the surface pressure of the impacts.

Furthermore, phase matching along the surface $z = 0$ dictates that an incoming plane GW incident at angle $\theta$ with respect to the surface normal imposes a horizontal wavenumber $k_x^{\rm s} = k_x^{\rm GW} = (\omega/c)\sin\theta$ on the excited seismic wave. From the dispersion relation $(k^{\rm s})^2 = (k_x^{\rm s})^2 + (k_z^{\rm s})^2 = (\omega/v_s)^2$, the vertical wavenumber of the induced shear wave is
\begin{equation}
  k_z^{\rm s} = \frac{\omega}{v_s}\sqrt{1 - \left(\frac{v_s}{c}\sin\theta\right)^2} \simeq \frac{\omega}{v_s}\left[1 + \mathcal{O}\!\left(\frac{v_s^2}{c^2}\right)\right].
  \label{eq:kz_refraction}
\end{equation}
Because $v_s/c \sim 10^{-5}$, the half-space acts as an extreme refractive medium: regardless of the GW incidence angle $\theta$, the induced seismic wave propagates almost purely along the inward surface normal ($-z$), with $u_x(z,t) \simeq U_0 e^{i(-k^{\rm s} z - \omega t)}$. Substituting Hooke's law $|\sigma_{xz}|_{z=0} = \mu k^{\rm s} |U_0| = \mu (\omega/v_s)|U_0|$ into the boundary condition $\sigma_{xz} = \sigma_{xz}^{\rm GW}$ of Eq.~\eqref{eq:surfacestress}, the shear modulus $\mu$ cancels out of the displacement amplitude, yielding Dyson's classic result:
\begin{equation}
  |U_0| = \frac{v_s}{\omega}|h_{xz}| = \frac{\lambda_s}{2\pi}|h_{xz}|,
  \label{eq:dyson_displacement}
\end{equation}
where $\lambda_s = 2\pi v_s/\omega$ is the seismic shear wavelength.

While Dyson's homogeneous half-space model captures the fundamental surface-traction mechanism, quantitative sensitivity modeling for lunar GW detection has advanced to account for the Moon's spherical geometry, internal stratification, and lateral heterogeneity. At millihertz and lower frequencies, where the seismic wavelength is comparable to or larger than the lunar radius $R$, the Moon responds globally through the excitation of low-degree spheroidal normal modes, in particular the quadrupole ($\ell=2$) modes. At higher frequencies the modal spectrum becomes quasi-continuous and the response approaches the local, boundary-driven regime described above, modified by the crustal layering. Early constraints on a stochastic GW background from Apollo seismic data accounted for the vertical stratification approximately, by replacing the constant half-space velocity in Eq.~\eqref{eq:dyson_displacement} with a frequency-dependent Rayleigh-wave phase velocity \cite{Coughlin_2014}. More recently, semi-analytical and normal-mode frameworks built on updated lunar interior models have unified the calculation of the lunar GW response from the millihertz normal-mode regime up to the decihertz band \cite{PhysRevD.109.064092,2024PhRvD.110f4025B}, and numerical simulations \cite{2026PhRvD.113b3031Z,2026PhRvL.137b1408Z} show that internal shear-modulus discontinuities, i.e.\ the term $h_{ij}\,\partial_j\mu$ in Eq.~\eqref{eq:dyson_eom}, together with lateral variations in crustal structure, can modify the surface response.

Crucially for the present study, these advances clarify which structural scales govern the GW coupling in the decihertz band. The uppermost meters of lunar regolith have very low shear velocities, $v_s\approx 40$--$50\,\mathrm{m\,s^{-1}}$ \cite{2023Icar..40615724I,Keil2024shallowcrust}. Decihertz seismic wavelengths, however, range from a few hundred meters at 1\,Hz to about 10\,km at 0.1\,Hz and thus extend far below this layer. Thin soft layers are almost transparent to the GW coupling, which is set instead by the shear moduli and shear-modulus jumps of the consolidated upper crust \cite{2024PhRvD.110f4025B,2026PhRvL.137b1408Z}; this is why we neglect the topmost layer and bracket $\mu$ (see ``\textbf{shear modulus and equivalent strain}'' part in Sec.~\ref{sec:param}). Because the sampled depth grows with the wavelength, the effective modulus increases toward lower frequencies, from the low values of the shallow layers at the upper end of the band to the much larger values of the deeper crust. Because both a passing GW and sporadic meteoroid impacts act primarily as boundary traction near the lunar surface, Eq.~\eqref{eq:surfacestress} provides a natural, weakly structure-dependent bridge between the two processes: rather than computing the complex, scattering-dominated displacement Green's functions of the Moon, we can compare the effective GW surface stress $\mu h$ directly against the stochastic surface pressure generated by meteoroid impacts.

\section{Calculation of a seismic background as a LGWA sensitivity limitation}
\label{sec:meteoriod_background}
Sec.~\ref{sec:dyson} shows that a GW acts on the Moon as a surface stress of magnitude $\mu h$. We now estimate the stochastic surface stress produced by sporadic meteoroid impacts and convert it to an equivalent strain. The calculation depends only weakly on the internal structure of the Moon, at the price that it yields the signal-to-noise ratio of a GW signal against the seismic background rather than the spectrum of the seismic noise itself.

\subsection{Theory}
\label{sec:theo}

Following the appendix of Harms et al. \cite{HaEA2021a}, we model the meteoroid forcing of the lunar surface as a shot-noise
process, under the following assumptions:
(i)~impacts arrive as a Poisson point process in time, with no temporal
clustering;
(ii)~impact sites are distributed uniformly over the lunar surface, with
no spatial clustering;
(iii)~the mass of each impactor is drawn independently of its arrival
time and location;
(iv)~the force time histories of individual impacts superpose linearly.

Let $F(>\!m)$ denote the cumulative meteoroid flux, i.e.\ the number of
impactors with mass greater than $m$ crossing unit area per unit time,
and define the differential flux
\begin{equation}
  n(m) \;\equiv\; -\frac{\mathrm{d}F(>\!m)}{\mathrm{d}m} \;\geq\; 0 .
\end{equation}
Under assumptions (i)--(iii), impacts with masses in $[m,m+\mathrm{d}m]$
strike the whole lunar surface $A = 4\pi R^2$ at a rate
$\mathrm{d}\lambda = A\,n(m)\,\mathrm{d}m$.

A single impact of mass $m$ transfers its normal momentum to the Moon
over the timescale $\tau$. We write its force time
history as $f(t;m)$, localized over a timescale $\sim \tau$ and normalized
by the effective seismic impulse
\begin{equation}
  \int_{-\infty}^{\infty} f(t;m)\,\mathrm{d}t \;=\; J(m) \;=\; \alpha m v ,
  \label{eq:impulse}
\end{equation}
where $v$ denotes the \textit{root-mean-square} of the normal
impact velocity (for an isotropic flux with a single characteristic impact velocity $v_{\rm imp}$, $v = v_{\rm imp}/\sqrt{2}$), and $\alpha$ is a dimensionless $\mathcal{O}(1)$ momentum-transfer factor: $\alpha=1$ for full transfer of the impactor momentum, our baseline (see Sec.~\ref{sec:param}), and $\alpha>1$ if ejecta enhance the momentum delivered to the Moon. With the Fourier
convention $\tilde{g}(\omega) = \int g(t)\,e^{i\omega t}\,\mathrm{d}t$,
Eq.~\eqref{eq:impulse} implies
\begin{equation}
  \bigl|\tilde{f}(\omega;m)\bigr|^2
  \;=\; \alpha^2 m^2 v^2\,W(\omega\tau),
  \label{eq:singlepulse}
\end{equation}
where the dimensionless window $W$ encodes the pulse shape and satisfies
$W(0)=1$ and $W(x)\to 0$ for $x\gg 1$. For a rectangular pulse of
duration $\tau$, $W(\omega\tau) = \mathrm{sinc}^2(\omega\tau/2)$ with
$\mathrm{sinc}\,x \equiv \sin x/x$; for a causal exponential pulse,
$f(t;m) = [J(m)/\tau]\,e^{-t/\tau}\Theta(t)$ with $\Theta$ the
Heaviside function, $W(\omega\tau) = 1/(1+\omega^2\tau^2)$. In both cases, the spectrum of a single impact is flat below the corner frequency $\omega_c \sim \tau^{-1}$.
For the raised-cosine source of \citet{Gudkova2011} with full duration $\tau$, used below, $W(\omega\tau)=\{\mathrm{sinc}(\omega\tau/2)/[1-(\omega\tau/2\pi)^2]\}^2$.

The surface-integrated normal force on the Moon is the superposition
$\mathcal{F}(t) = \sum_k f(t-t_k; m_k)$. Under assumptions (i)--(iv),
$\mathcal{F}(t)$ is wide-sense stationary, and Campbell's theorem for
filtered Poisson processes gives its two-sided power spectral density
(PSD) as the rate-weighted integral of the single-event spectral
energy,
\begin{align}
  S_{\mathcal{F}}^{(2)}(\omega)
  &= \int_0^\infty \frac{\mathrm{d}\lambda}{\mathrm{d}m}\,
        \bigl|\tilde{f}(\omega;m)\bigr|^2\,\mathrm{d}m
  \nonumber \\ &= A \alpha^2 v^2\,W(\omega\tau)\int_0^\infty m^2 n(m)\,\mathrm{d}m ~,
  \label{eq:campbell}
\end{align}
where we ignore the dependence of $\tau$ on $m$ (see ``\textbf{source duration}'' part in Sec.~\ref{sec:param}).

We define the equivalent pressure as the surface-averaged normal
traction,
\begin{equation}
  p(t) \;\equiv\; \frac{\mathcal{F}(t)}{A} .
  \label{eq:pdef}
\end{equation}
In this work $A$ is exactly the surface of the whole Moon, and two remarks for clarification are left here (see Appendix~\ref{app:angular} for more discussions). First, $p(t)$
preserves the total effective seismic impulse of the impacts; it is the spatially uniform component of the traction field. Second, it is a global area-averaged normal-traction proxy: a spatially resolved displacement field would additionally require the Moon's elastic Green's functions and spatial distribution of the impacts, which lie outside the inputs considered here.

Combining Eqs.~\eqref{eq:singlepulse}--\eqref{eq:pdef}, and
converting to the one-sided PSD in Hz, $S_p(f) = 2\,S_p^{(2)}(2\pi f)$
for $f>0$, we obtain
\begin{equation}
  S_p(f) \;=\; \frac{2 \alpha^2 v^2}{A}\,W(2\pi f\tau)
  \int_0^{m_{\rm max}} m^2\left[-\frac{\mathrm{d}F(>\!m)}{\mathrm{d}m}\right]
  \mathrm{d}m ,
  \label{eq:Sp}
\end{equation}
which requires a cutoff $m_{\rm max}$ at large $m$ (see ``\textbf{cutoff mass and observation time}'' part in Sec.~\ref{sec:param}).
For frequencies well below the corner, $f \ll (2\pi\tau)^{-1}$, setting the
window $W\simeq 1$ and substituting $v=v_{\text{imp}}/\sqrt{2}$ yields the white spectrum,
\begin{align}
  \sqrt{S_p} & \simeq \alpha v_{\rm imp}\sqrt{\frac{1}{A}\int_0^{m_{\rm max}} m^2 \left( -\frac{\mathrm{d}F}{\mathrm{d}m}  \right)\,
  \mathrm{d}m}  ,
  \label{eq:sqrt_Sp}
\end{align}
with units of $\mathrm{Pa\,Hz^{-1/2}}$. Since $\tau\lesssim 0.25$\,s for the impacts that dominate the background (see Sec.~\ref{sec:param}), the white regime covers the LGWA band up to $\sim0.1$--$1$\,Hz, and $W=1$ is conservative above. We note that the mass
integral in Eqs.~\eqref{eq:Sp}--\eqref{eq:sqrt_Sp} is dominated by
the massive end of the flux (see Sec.~\ref{sec:param}), so $S_p$ is an ensemble-averaged quantity that describes a stationary background only if the dominant impacts are frequent compared with the observation time; this is the reason for the cutoff $m_{\rm max}$ introduced below.

\subsection{Parameter selections}
\label{sec:param}

\begin{figure*}[t]
    \centering
    \includegraphics[width=0.9\textwidth]{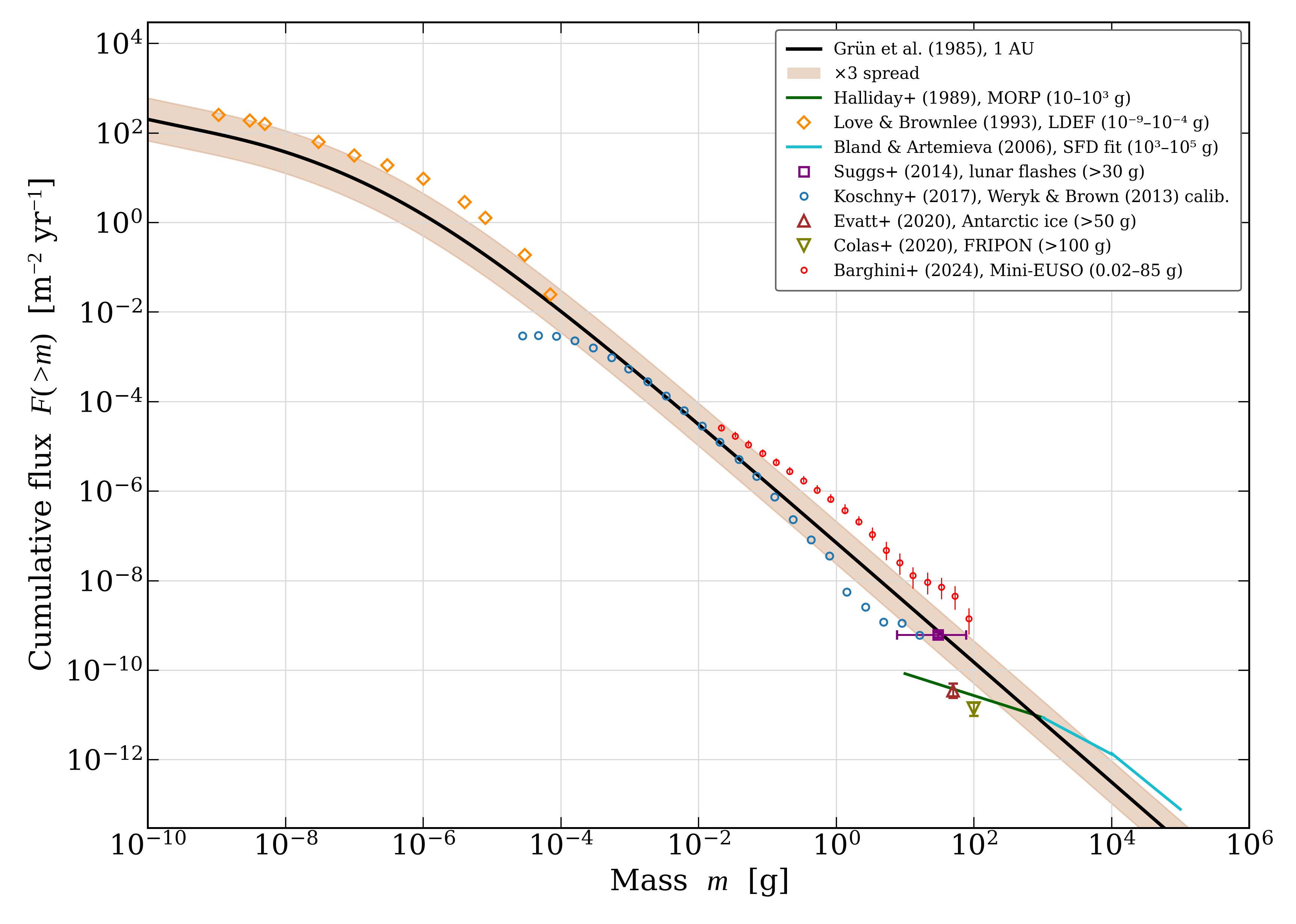}
    \caption{Cumulative meteoroid flux $F(>m)$ as a function of mass m. The solid black curve is the interplanetary flux law of Gr\"un et al. \cite{Grun1985} at 1 AU, with the factor-of-three spread shaded around it. The AI tool Kimi K3 was used to assist with organizing the published data and preparing this summary figure. The authors reviewed and verified all AI-generated content and made corrections where necessary.
    }
    \label{fig:massflux}
\end{figure*}

\begin{figure*}[t]
    \centering
    \includegraphics[width=0.90\linewidth]{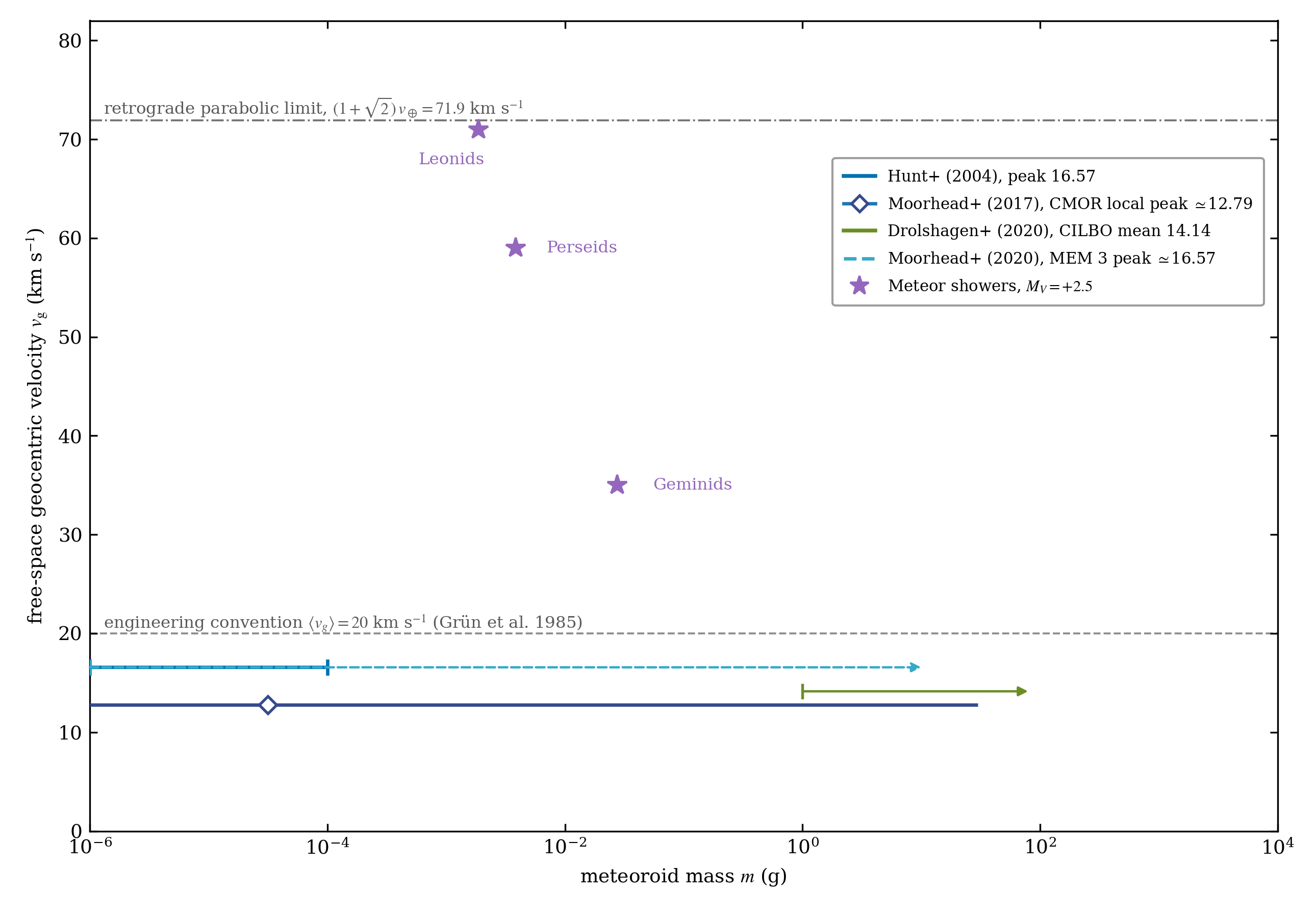}
    \caption{
    Characteristic free-space geocentric speeds $v_g$ of meteoroids~\cite{Hunt2004,Moorhead2017,Drolshagen2020,Moorhead2020}. Where the source explicitly gives an atmospheric-entry or top-of-atmosphere speed $V$, the quoted value is converted using $v_g=(V^2-v_{{\rm esc},\oplus}^2)^{1/2}$ with $v_{{\rm esc},\oplus}=11.2~{\rm km\,s^{-1}}$ \cite{Pokorny2019}. Capped bars denote published finite mass ranges; arrows denote lower thresholds without asserted upper endpoints, and the short vertical ticks are not uncertainty bars. For CMOR, the diamond marks the log-center of its modal bin. Shower stars use free-space stream speeds from observations \cite{Jenniskens1994,Jenniskens2000,Drolshagen2020}; their abscissae are representative masses at $M_V=+2.5$ from the formula in \citet{Hughes1995}. These source-specific statistics do not define a universal mass--velocity relation.
    The AI tool Kimi K3 was used to assist with organizing the published data and preparing this summary figure. The authors reviewed and verified all AI-generated content and made corrections where necessary.}
    \label{fig:velocity}
\end{figure*}

\textit{\textbf{Flux and velocity.}} We describe the meteoroid influx by the cumulative flux model of
Gr\"un et al.~\cite{Grun1985}, which gives the number of meteoroids
with mass greater than $m$ impacting unit area per second onto one side
of a flat plate with a $2\pi$~sr field of view, in interplanetary
space at 1~AU,
\begin{align}
F(>m) = & \left(c_1 m^{0.306} \nonumber +c_2\right)^{-4.38}
 \\ & + c_3\left(m+c_4 m^2+c_5 m^4\right)^{-0.36}
 \nonumber \\ &+ c_6\left(m+c_7 m^2\right)^{-0.85} ,
\label{eq:grun}
\end{align}
with $m$ in grams and the constants $c_i$ given in
Ref.~\cite{Grun1985}. Since a horizontal element of the lunar surface
presents exactly this geometry to the near-isotropic flux, we
adopt Eq.~\eqref{eq:grun} directly, with no plate-to-sphere conversion
factor. The model is valid over $10^{-14}\,\mathrm{g}\lesssim m\lesssim
10^{2}\,\mathrm{g}$, has survived four decades of independent tests
within a factor of about three to five~\cite{Halliday1989,Love1993,Bland2006,Drolshagen2008,Koschny2017,Evatt2020,Colas2020,Barghini2024}, and
agrees with the lunar impact-flash measurement
$F(>30\,\mathrm{g})=6.14\times10^{-10}\,\mathrm{m^{-2}\,yr^{-1}}$ \cite{Suggs2014} to within 22\,\%. Fig.~\ref{fig:massflux} shows the relevant experimental constraints (in the high scenario below we extrapolate Eq.~\eqref{eq:grun} to $m_{\rm max}\approx350$\,g, slightly beyond its validity range; the local slope $s\simeq1.34$ is unchanged there). Because we do not resolve spatial variations of the flux over the lunar surface, we take a single characteristic impact speed $v_{\rm imp}$, varying from $20$~km\,s$^{-1}$ to $30$~km\,s$^{-1}$, in our scenarios (Table~\ref{tab:param}). This interval is a deliberate scenario choice, not a fit to a universal mean: its upper value exceeds the Gr\"un engineering convention $v_g\simeq20~{\rm km\,s^{-1}}$ and the published means and distribution peaks summarized in Fig.~\ref{fig:velocity}~\cite{Hunt2004,Moorhead2017,Drolshagen2020,Moorhead2020,NRC2011}. In fact, the fireball sample suggests that the observed speed distribution shifts toward lower values for large meteoroids ($m>0.5~$kg), consistent with a lower characteristic, and possibly mean, speed at the kilogram-scale end \cite{Borovicka2022}. The remaining corrections are small: lunar gravitational focusing enhances the flux by $(v_{\rm esc}/v_{\rm imp})^2\lesssim 2\,\%$ at these speeds ($v_{\rm esc}=2.38$~km\,s$^{-1}$)~\cite{Pokorny2019}; and only the normal velocity component transfers momentum, which for an isotropic flux gives the flux-weighted rms normal speed $v=v_{\rm imp}/\sqrt{2}$, already included in Eq.~\eqref{eq:sqrt_Sp}. A dedicated joint model is not available for our mass range: the state-of-the-art engineering model MEM~3 provides a speed- and direction-resolved flux only in numerical, binned form and with a lower mass cutoff of $10^{-6}\,\mathrm{g}$; its flux can be scaled to an arbitrary limiting mass. Moreover, it applies a single common mass distribution, the Gr\"un law itself, to all of its source populations, so that its velocity distribution is independent of mass by construction~\cite{Moorhead2020}. 

\begin{figure}[t]
    \centering
    \includegraphics[width=0.95\linewidth]{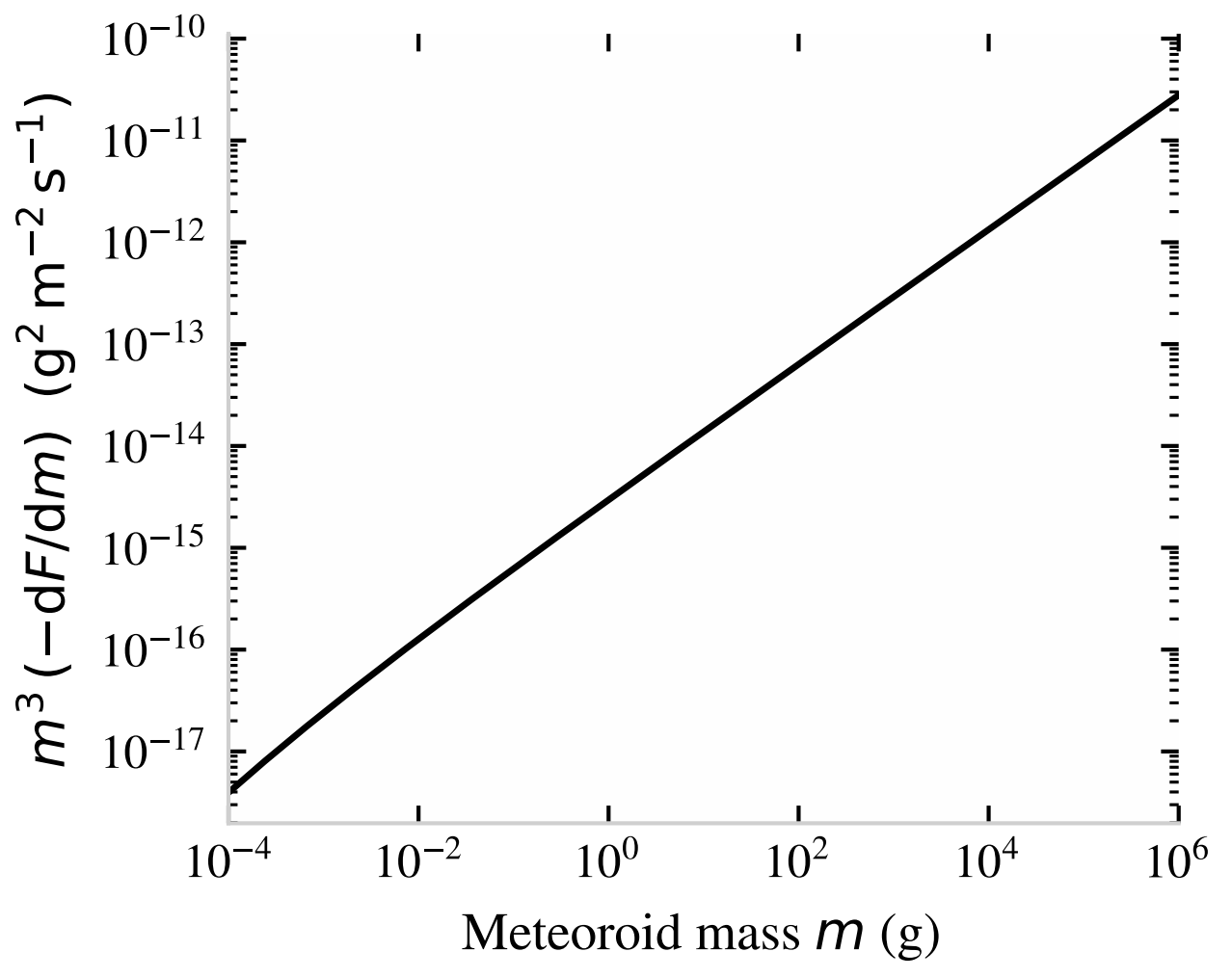}
    \caption{Mass-weighted differential flux moment $m^{3}\,(-\mathrm{d}F/\mathrm{d}m)$ of interplanetary meteoroids, evaluated from the analytic cumulative flux model of \citet{Grun1985}. The extra factor of $m$ converts the integrand $\mathrm{d}\mathcal{M}_2 /\mathrm{d}m \equiv m^{2}(-\mathrm{d}F/\mathrm{d}m)$ into the contribution per unit logarithmic mass interval, $\mathrm{d}\mathcal{M}_2/\mathrm{d}\ln m=m^{3}(-\mathrm{d}F/\mathrm{d}m)$, so that equal intervals along the horizontal axis carry equal integration weight. Note that the vertical axis is logarithmic, so the apparent area under the curve compresses the true relative contributions.}
    \label{fig:grun_m3}
\end{figure}

\textit{\textbf{Cutoff mass and observation time.}}
If extrapolated to arbitrarily large masses, the mass integral in
Eqs.~\eqref{eq:Sp}--\eqref{eq:sqrt_Sp} grows without bound, because in this limit the first Gr\"un term dominates, and $F(>m)\simeq k_{\text{G}} m^{-s}$ [$k_{\text{G}} = c_1^{-4.38}$, $s=4.38\times0.306\simeq 1.34$; Eq.~\eqref{eq:grun}].
So $\int_0^{m_{\rm max}} m^2 n\,\mathrm{d}m\propto m_{\rm max}^{\,2-s}$ diverges. Fig.~\ref{fig:grun_m3} clearly reflects this tendency. In this large-mass limit, Eq.~\eqref{eq:sqrt_Sp} can be approximated as
\begin{align}
  \sqrt{S_p} \;\simeq\; & 1.52\times 10^{-12} \,\mathrm{Pa\,Hz^{-1/2}}\;\nonumber\\
   &\times \,
  \alpha\left(\frac{v_{\rm imp}}{30\,\mathrm{km\,s^{-1}}}\right)
  \left(\frac{A}{3.79\times 10^{13}~\text{m}^2}\right)^{-0.5}
  \nonumber \\
  &\times\left(\frac{k}{k_{\text{G}}}\right)^{0.5}\left(\frac{m_{\rm max}}{100\,\mathrm{g}}\right)^{0.330} ~.
  \label{eq:Sp_mmax_scaling}
\end{align}
where $k$ is an $\mathcal{O}(1)$ factor describing the uncertainty in the observed flux compared with original Gr\"un law (see Fig.~\ref{fig:massflux}), and $k_{\text{G}}$ represents the coefficient in the original law.
To avoid this divergence, in the following analysis impactors so massive
that they strike the Moon less often than once per time $T$ are not treated
as part of the stationary background. We assume that such events can be
identified individually and extracted from the data (notched). This
requires that the seismic signal of an excluded event stays above the
background for a time $d\ll T$, so that successive events do not overlap;
the fraction of observing time lost is then of order $d/T$. Lunar seismic
events are known for unusually long codas, lasting an hour or more because
of strong scattering in the regolith
\cite{Latham1970,Lognonne2009}, so that impacts arriving at hourly
intervals or less overlap and form a continuous background
\cite{Lognonne2009}. For a rare, massive event, however, what matters is
the time during which its signal exceeds the background, which is shorter
than its total coda. The choice of $T$ is therefore an assumption on the
notch duration: a short $T$ lowers the background but requires short,
well-identified events, whereas a long $T$ tolerates long codas at the
price of a higher background. We therefore bracket this assumption and take
$T=100$\,s as an optimistic choice in the low scenario, $T=10^{3}$\,s in
the medium scenario, and $T=10^{4}$\,s in the high scenario, which exceeds
the typical coda duration. A dedicated study of event identification is
beyond the scope of this work. We define the cutoff by
\begin{equation}
  A\,F(>\!m_{\rm max})\,T = 1 ,
  \label{eq:mmax}
\end{equation}
i.e.\ $m_{\rm max}$ is the mass above which the impact rate on the whole
lunar surface falls below $1/T$. Close to the cutoff the flux can be approximated as
$F\simeq k m^{-s}$, so that
\begin{align}
    m_{\rm max} \simeq\; & 27.8\,\mathrm{g}\,
  \left(\frac{k}{k_{\text{G}}}\right)^{0.746}\nonumber\\
  &\times \left(\frac{A}{3.79\times 10^{13}~\text{m}^2}\right)^{0.746}
  \left(\frac{T}{1000\,\mathrm{s}}\right)^{0.746}
  ~,
  \label{eq:mass_cutoff}
\end{align}
Eq.~\eqref{eq:sqrt_Sp} then takes the closed form
\begin{align}
  \sqrt{S_p} \;\simeq\; & 1\times 10^{-12}\,\mathrm{Pa\,Hz^{-1/2}}\; \nonumber\\
  &\times\,\alpha\,
  \left(\frac{v_{\rm imp}}{30\,\mathrm{km\,s^{-1}}}\right) \left(\frac{k}{k_{\text{G}}}\right)^{0.746}\nonumber\\
  & \times\left(\frac{A}{3.79\times 10^{13}~\text{m}^2}\right)^{-0.254}
  \left(\frac{T}{1000\,\mathrm{s}}\right)^{0.246} ,
  \label{eq:Sp_AT_scaling}
\end{align}
where Eq.~\eqref{eq:mmax} has been used to eliminate $m_{\rm max}$.
The noise hence depends only weakly on both
$A$ and $T$, and is proportional to $\alpha v_{\rm imp}$; a flux higher by a factor $k/k_{\rm G}$ at fixed $T$ raises $m_{\rm max}$ and, by Eq.~\eqref{eq:Sp_AT_scaling}, $\sqrt{S_p}$ by $(k/k_{\rm G})^{0.746}$, as in the high scenario below.

\begin{figure*}[t]
    \centering
    \includegraphics[width=0.9\textwidth]{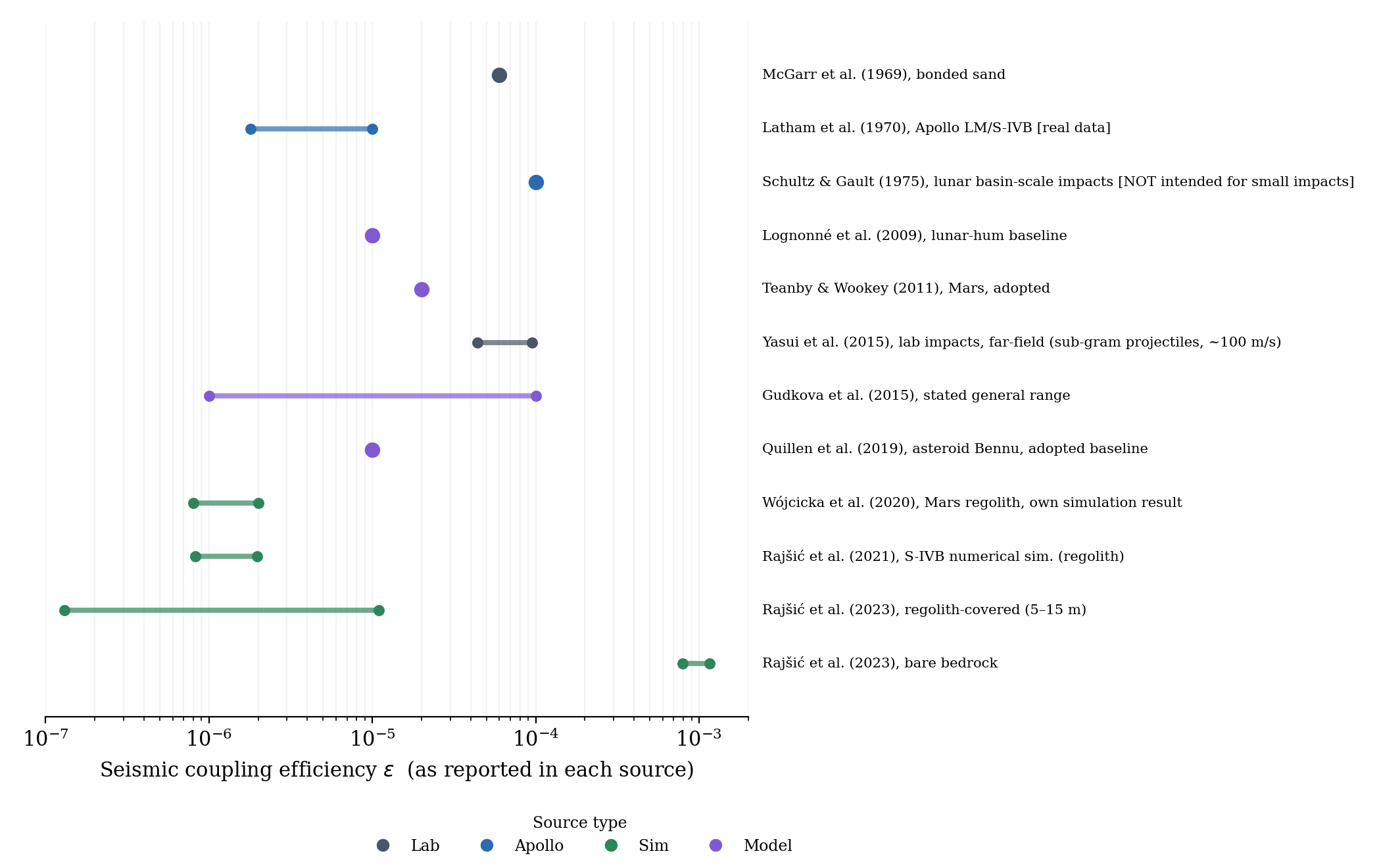}
    \caption{Seismic coupling efficiency $\varepsilon$ reported across laboratory experiments, real Apollo seismic data, numerical impact simulations, and adopted/recommended values in the literature. Colors indicate evidence type (see legend). Shown for context only: in our calculation the force of an impact is set by the impactor momentum ($\alpha=1$), and $\varepsilon$ is an output of the source model. Claude (Anthropic) was used to assist with organizing the published data and preparing this summary figure; the authors verified the result.}
    \label{fig:epsalpha}
\end{figure*}

\textit{\textbf{Efficiency.}} The lunar surface is covered in a thick layer of porous, uncompressed dust and rock (regolith). This material is highly inefficient at transmitting energy; it acts as a shock absorber, ``muffling" the impact by converting energy into heat and compaction rather than elastic waves. Reported values of the meteoroid-to-seismic energy conversion efficiency $\varepsilon$ span several orders of magnitude, from laboratory hypervelocity-impact experiments into bonded sand ($\varepsilon\sim6\times10^{-5}$; \citet{McGarr1969}), real lunar seismic data from the Apollo artificial impacts ($\varepsilon\sim2\times10^{-6}$ to $10^{-5}$; \citet{Latham1970}), and numerical impact simulations of both the Moon and Mars ($\varepsilon\sim10^{-7}$ to $10^{-5}$ for regolith-covered targets; \citet{Rajsic2021,Rajsic2023,Wojcicka2020}). This scatter arises primarily from target properties: consolidated, non-porous bedrock couples far more efficiently ($\varepsilon\sim10^{-3}$; \citet{Rajsic2023}), or $\sim10^{-4}$ for basin-scale lunar impacts (\citet{SchultzGault1975}), than porous regolith. Adopted or recommended baseline values for regolith-covered surfaces cluster around $\varepsilon\sim10^{-5}$ (\citet{Lognonne2009,TeanbyWookey2011,Gudkova2015}), comparable with the value adopted for the rubble-pile asteroid Bennu (\citet{Quillen2019}), whereas direct laboratory measurements at sub-kilogram impactor masses lie higher, $\varepsilon\approx4.4\times10^{-5}$--$9.5\times10^{-5}$ (\citet{Yasui2015}). A representative overview of the literature is shown in Fig.~\ref{fig:epsalpha}.

In our calculation, the force of a single impact is set by the impactor momentum, $J=\alpha mv$ [Eq.~\eqref{eq:impulse}] with $\alpha=1$: the full momentum is transferred to the surface, and the partition of the impact energy does not enter the surface traction. Source models based on the impactor momentum~\cite{Lognonne2009,Gudkova2011,Gudkova2015} take a seismic impulse $J=Smv$ (i.e.\ $\alpha=S$ in our notation), equal to the momentum transferred to the source area, with an amplification factor $S\gtrsim1$ ($S=1$ for a perfectly inelastic and $S=2$ for a perfectly elastic impact, larger if ejecta dominate), and derive $\varepsilon$ from it. Numerical simulations of the Apollo S-IVB impacts likewise take the equivalent seismic source to be a vertical force $F_z=\mathrm{d}p_z/\mathrm{d}t$, with $p_z$ the vertical momentum transferred to the target, including that carried by ejecta~\cite{Rajsic2021}. In this picture $\varepsilon$ is an output of the source model and not an input: most of the impact energy is deposited as heat, compaction and fracturing~\cite{Gudkova2015,Daubar2018} in the nonlinear near-source (shock) regime that precedes the elastic wave, and only a small fraction is radiated as seismic waves, as quantified by the values of $\varepsilon$ above. The impedance mismatch at the source further limits the seismic displacement generated by an impact, whereas the GW acts directly as an effective stress $\mu h$ [Eq.~(\ref{eq:surfacestress})] and does not suffer from it. We therefore adopt $\alpha=1$ as the baseline. A larger momentum transfer, e.g.\ from ejecta ($\alpha>1$), would raise $\sqrt{S_p}$ in proportion [Eq.~\eqref{eq:Sp_AT_scaling}].

We then consider three benchmark scenarios (Table~\ref{tab:param}) that bracket the uncertainty in the flux, the impact velocity, the observation time $T$ and the shear modulus: a low-noise scenario ($v_{\rm imp}=20$\,km\,s$^{-1}$, $k/k_{\rm G}=1/3$, $T=100$\,s, $\mu=10$\,GPa), a medium scenario ($20$\,km\,s$^{-1}$, $1$, $10^3$\,s, $2$\,GPa) and a high-noise scenario ($30$\,km\,s$^{-1}$, $3$, $10^4$\,s, $0.5$\,GPa). The pairing of $\mu$ with the noise level is a bracketing convention and not a physical correlation (see ``\textbf{shear modulus and equivalent strain}'' part in Sec.~\ref{sec:param}).

\begin{figure*}[t]
    \centering
    \includegraphics[width=0.9\textwidth]{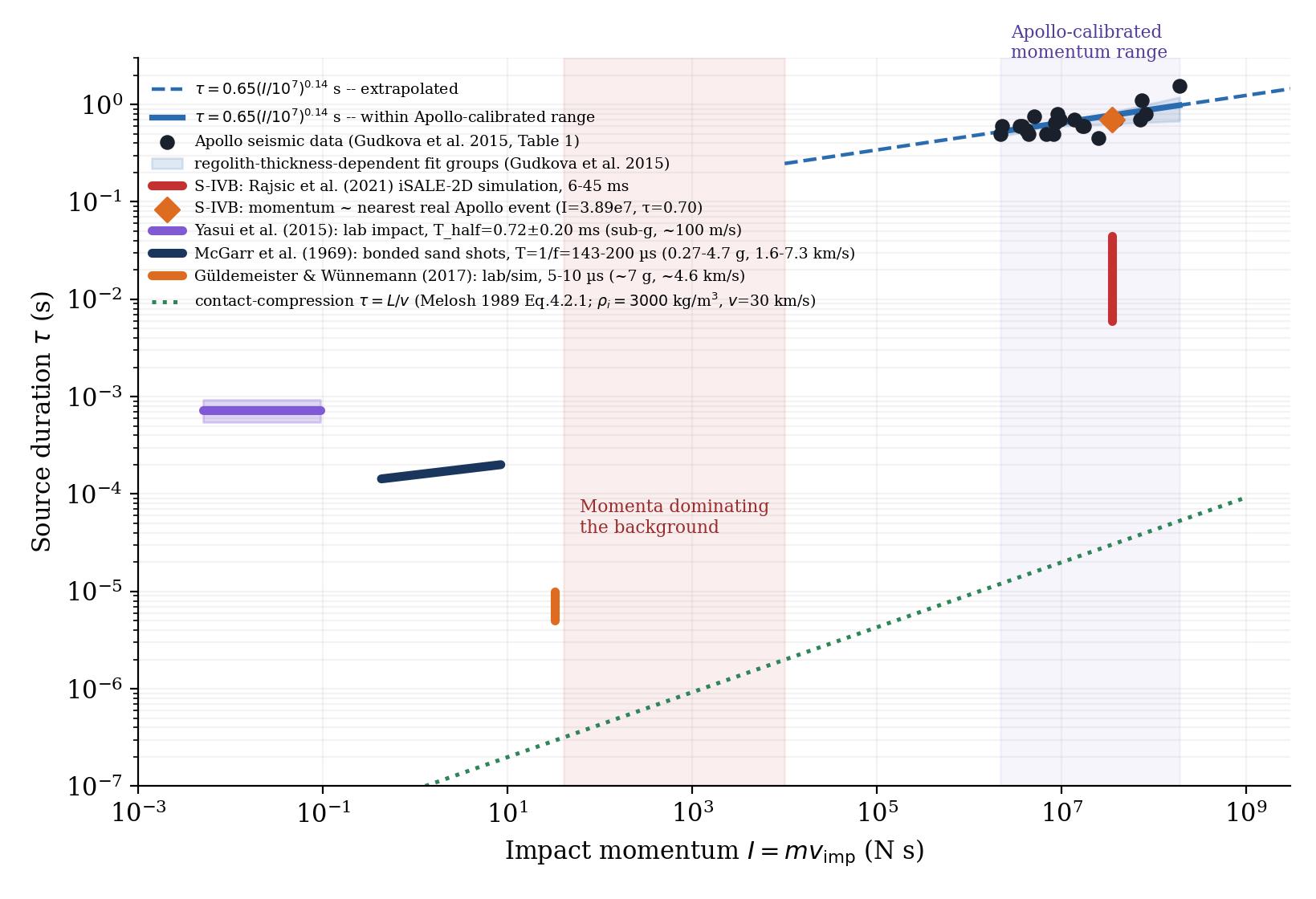}
    \caption{Source duration $\tau$ as a function of impact momentum $I=mv_{\rm imp}$, from real Apollo seismic data and the calibrated momentum-cutoff scaling law (\citet{Gudkova2011,Gudkova2015}, solid within the Apollo-calibrated momentum range, dashed where extrapolated), direct laboratory measurements (\citet{McGarr1969,Yasui2015,Guldemeister2017}), numerical simulations (\citet{Rajsic2021}), and the classical contact-compression estimate (\citet{Melosh1989}). The red band marks the impactor momenta that dominate the background, $I\sim4\times10^{1}$--$10^{4}$\,N\,s (Table~\ref{tab:param}); it lies below the Apollo-calibrated range (purple band), where the extrapolated scaling law and the laboratory measurements differ by several orders of magnitude (see text). Claude (Anthropic) was used to assist with organizing the published data and preparing this summary figure; the authors verified the result.}
    \label{fig:tauvsmomentum}
\end{figure*}

\textit{\textbf{Source duration.}}
The source duration $\tau$ of an individual impact enters only through the
window $W(\omega\tau)$, i.e.\ through the corner frequency
$f_c=1/(2\pi\tau)$; the white level in Eq.~\eqref{eq:sqrt_Sp} does not depend on it.
Reported values of $\tau$ span more than five orders of magnitude and depend on impactor
momentum $I=mv_{\rm imp}$. At the seismic-network scale, artificial and natural lunar
impacts with $I\sim10^{6}$--$10^{8}$\,N\,s (masses $10^2$--$10^4$\,kg) give
$\tau\sim0.4$--$1.6$\,s, and the momentum-cutoff scaling law calibrated on
Apollo data, $\tau=\tau_0(I/10^7\,\mathrm{N\,s})^\beta$ with $\tau_0=0.65$\,s and
$\beta=0.14$ (\citet{Gudkova2011,Gudkova2015}; practical form in
\citet{Schmerr2019}), gives $\approx0.5$--$0.9$\,s over this range.
At the momenta that dominate our background,
$I\sim4\times10^{1}$--$10^{4}$\,N\,s (set by $m_{\rm max}v_{\rm imp}$ in Table~\ref{tab:param}), this law lies
two to five decades below its calibration range; extrapolated, it gives
$\tau\approx0.10$--$0.25$\,s, with $\tau$ the full duration of the raised-cosine source of \citet{Gudkova2011}, whose half-power frequency is $f\simeq0.72/\tau\approx3$--$6$\,Hz; an exponential pulse of the same $\tau$ has $f_c=1/(2\pi\tau)\approx0.6$--$1.4$\,Hz. Since smaller impacts are expected to have shorter source durations, this is an upper estimate.
Laboratory measurements at comparable or lower momenta give much shorter durations:
$\tau\sim5$--$10\,\mu$s for a $\sim7$\,g iron projectile at $I\approx32$\,N\,s
(\citet{Guldemeister2017}), $\tau\sim143$--$200\,\mu$s for sub-5\,g impacts
into sand at $I\approx0.4$--$8$\,N\,s (\citet{McGarr1969}), and
$\tau\sim0.72$\,ms for sub-gram projectiles (\citet{Yasui2015}); numerical
simulations give $\tau\sim6$--$45$\,ms for the Apollo S-IVB impact
(\citet{Rajsic2021}) and $\tau\sim0.05$--$8.4$\,ms for small craters on Mars
(\citet{Rajsic2023}). These two classes of values most likely refer to different
quantities: the laboratory and numerical values describe the near-source contact
and pressure pulse (the contact-compression time $L/v$ of \citet{Melosh1989}
is less than a $\mu$s at $I\sim10^2$\,N\,s), whereas the Apollo values are effective source durations obtained by fitting the cutoff frequency of far-field lunar seismic spectra, which \citet{Gudkova2011} attribute to the duration of the impact process, including crater formation. A representative overview is shown in
Fig.~\ref{fig:tauvsmomentum}.
Because $W\le1$ for any $\tau$, a longer $\tau$ can only reduce the noise at
frequencies above $f_c$, never raise it. We therefore adopt $W=1$, i.e.\ we treat
the background as flat over the decihertz band, which is conservative; even the Apollo-extrapolated values ($\tau\approx0.1$--$0.25$\,s) would lower the noise amplitude by less than 4\% at 1\,Hz (raised-cosine pulse; at most 20--46\% for an exponential pulse with the same $\tau$) and by less than 2\% at 0.1\,Hz. The surface-stress amplitude for the low, medium and high scenario (with $\alpha=1$) is then
\begin{equation}
\sqrt{S_p}\approx 1.6\times10^{-13},\ 6.6\times10^{-13},\ 4.0\times10^{-12}\,\text{Pa~Hz}^{-1/2},
\label{eq:backgroundstress}
\end{equation}
essentially independent of frequency across the LGWA band
(Table~\ref{tab:param}).

\textit{\textbf{Shear modulus and equivalent strain.}}
It is convenient to express the background as an equivalent strain amplitude spectral density,
\begin{equation}
  h_{\rm m}(f)\equiv\frac{\sqrt{S_p(f)}}{\mu},
  \label{eq:hm}
\end{equation}
i.e.\ the strain of a GW that would produce the same surface stress, which can be compared directly with detector sensitivity curves (multiplying by $\sqrt{f}$ gives the dimensionless characteristic strain).
To convert $\sqrt{S_p}$ to $h_{\rm m}$, we must specify the effective shear modulus $\mu = \rho v_{s}^{2}$ governing the GW coupling. In global lunar interior inversions, such as the review by \citet{2019SSRv..215...50G}, whose structural parameters were also adopted in recent lunar GW response calculations~\cite{2024PhRvD.110f4025B}, estimates of the near-surface crustal properties have remained largely consistent with earlier models used to evaluate frequency-dependent effective moduli via Rayleigh-wave dispersion relations~\cite{Coughlin_2014}. Specifically, the lower bounds in the upper crust are approximately $\rho \simeq 2.5\mathrm{~g~cm^{-3}}$ and $v_{s} \simeq 0.5\mathrm{~km~s^{-1}}$ (corresponding to $\mu = \rho v_{s}^{2} \simeq 0.6\mathrm{~GPa}$), implying that an explicit recalculation of the dispersion relation would not yield a significantly lower effective shear modulus. Although local surveys of the topmost $\lesssim 100\mathrm{~m}$ of regolith report ultralow shear-wave velocities of $\approx40$--$50\mathrm{~m~s^{-1}}$ \cite{2023Icar..40615724I,Keil2024shallowcrust}, adopting such extreme near-surface values is not justified here for two reasons. First, shallow local profiles do not provide globally self-consistent inversions that jointly constrain $\rho$, $v_{p}$, and $v_{s}$. Second and more importantly, in a stratified medium, gravitational-wave driving traction arises at interfaces across which the shear modulus changes (Sec.~\ref{sec:dyson}), and the seismic wavelength in the decihertz band spans hundreds of meters. Consequently, the kilometer-scale consolidated sub-regolith and upper crust dominate the effective surface traction (and GW-induced vibration) \cite{2024PhRvD.110f4025B,2026PhRvL.137b1408Z}, rendering meter-scale surficial layers unimportant. The effective modulus is in fact frequency dependent. Layered structures that reach a depth of only a fraction of the shear wavelength can be represented by a single effective layer with a shear modulus representative of the deeper structures \cite{2024PhRvD.110f4025B}. Accordingly, the low modulus of the near-surface layers ($\mu\approx0.5$--$0.6\mathrm{~GPa}$) governs the coupling around 1\,Hz, whereas the stiffer deeper layers ($\mu\gtrsim10\mathrm{~GPa}$) govern it at frequencies below a few hundred millihertz~\cite{Coughlin_2014,2019SSRv..215...50G}. Rather than computing a full frequency-dependent shear-modulus curve, we bracket the crustal uncertainty by adopting three representative constant values: $\mu = 0.5$, $2$, and $10\mathrm{~GPa}$ for the high-, medium-, and low-noise scenarios, respectively (where the ordering follows from $h_{m} \propto \mu^{-1}$). The pairing of $\mu$ with the scenario is a bracketing convention, and the constant values are conservative in the most sensitive part of the band, where an estimate of $\mu$ at a depth below a few kilometers gives $\mu\sim26$\,GPa, larger than all three values adopted here. The resulting strain spectral densities $h_{m}$ across the three benchmark scenarios are listed in Table~\ref{tab:param}. Note that even for the lowest crustal modulus ($\mu = 0.5\mathrm{~GPa}$), the high-scenario strain level just reaches $h_{m} \simeq 8 \times 10^{-21}\mathrm{~Hz^{-1/2}}$. Expressing Eq.~(\ref{eq:hm}) in terms of the medium-scenario reference parameters yields the scaling relation
\begin{align}
    h_{\rm m} \simeq & 3.3\times 10^{-22} \alpha\,\mathrm{Hz^{-1/2}}\; \nonumber\\
  &\times \left(\frac{\mu}{2~\text{GPa}}\right)^{-1} 
  \left(\frac{v_{\rm imp}}{20\,\mathrm{km\,s^{-1}}}\right) \left(\frac{k}{k_{\text{G}}}\right)^{0.746}\nonumber\\
  & \times\left(\frac{A}{3.79\times 10^{13}~\text{m}^2}\right)^{-0.254}
  \left(\frac{T}{1000\,\mathrm{s}}\right)^{0.246}~.
  \label{eq:meteo_strain_hm}
\end{align}


\begin{table}[htbp]
\centering
\footnotesize
\setlength{\tabcolsep}{3pt}
\caption{\label{tab:param}Characteristic parameters for meteoroid spectrum calculation across the three benchmark scenarios: low, medium, and high. All values are for $A=4\pi R^2$, $\alpha=1$ and the cutoff of Eq.~\eqref{eq:mmax}, with $h_{\rm m}=\sqrt{S_p}/\mu$. The values of $\mu$ are paired with the noise level as a bracketing convention (see ``\textbf{shear modulus and equivalent strain}'' part in Sec.~\ref{sec:param}). $m_{\rm max}$ and $\sqrt{S_p}$ are obtained from the full Gr\"un law; the scaling relations of Eqs.~\eqref{eq:Sp_AT_scaling} and \eqref{eq:meteo_strain_hm} reproduce them to within $\sim$4\,\%.}
\begin{ruledtabular}
\begin{tabular}{lccc}
Quantity & Low & Medium & High \\
\noalign{\smallskip}
\hline
$v_{\mathrm{imp}}\ (\mathrm{km\,s^{-1}})$ & $20$ & $20$ & $30$ \\
Flux factor $k/k_{\text{G}}$& $1/3$ & $1$ & $3$ \\
$T$ (s) & 100 & 1000 & 10000 \\
$m_{\rm max}$ (g) & 2.17 & 27.8 & 353 \\
$m_{\rm max}v_{\rm imp}$ (N\,s) & 43.5 & 555 & $1.06\times 10^4$ \\
$\mu$ (GPa) & $10$ & $2$ & $0.5$ \\
$\sqrt{S_p}\ (\mathrm{Pa\,Hz^{-1/2}})$ & $1.6\times10^{-13}$ & $6.6\times10^{-13}$ & $4.0\times10^{-12}$ \\
$h_{\rm m}\ (\mathrm{Hz^{-1/2}})$ & $1.6\times10^{-23}$ & $3.3\times10^{-22}$ & $7.9\times10^{-21}$ \\
\end{tabular}
\end{ruledtabular}
\end{table}

\subsection{Horizon redshift}
\label{sec:horizon}

\begin{figure}
    \centering
    \includegraphics[width=0.99\linewidth]{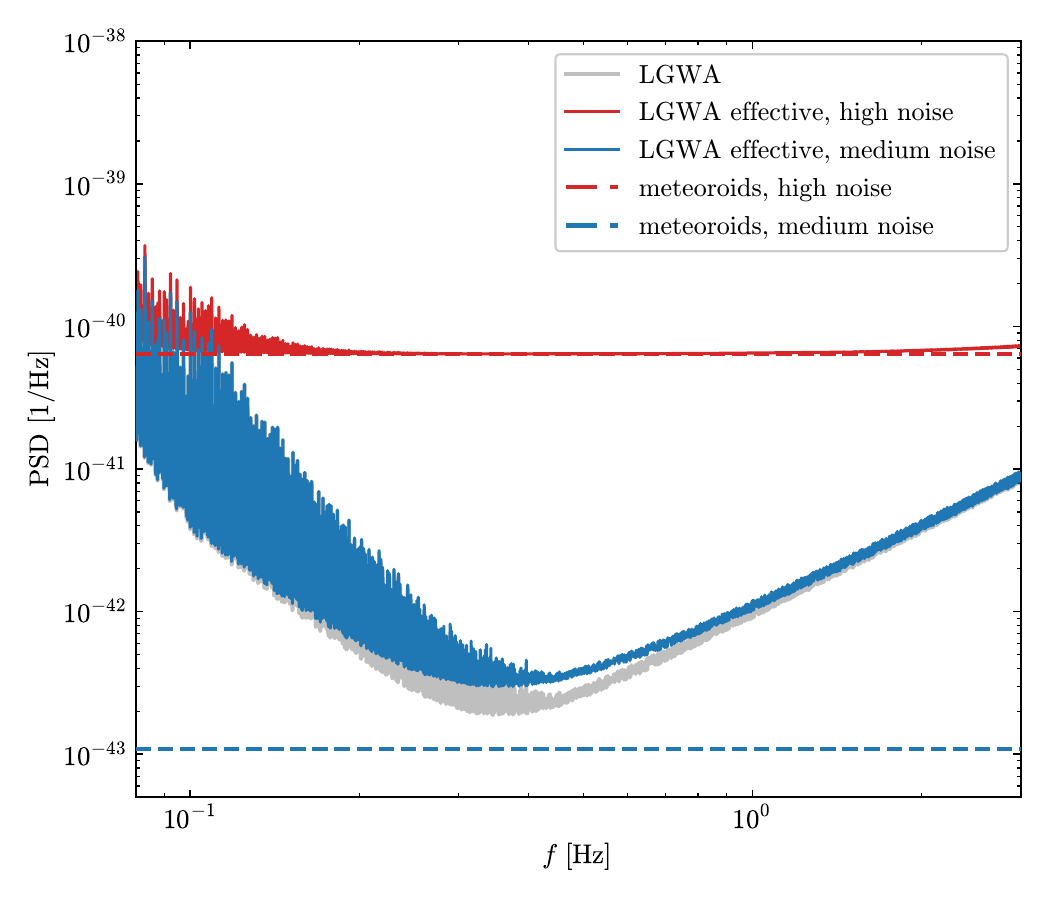}
    \caption{Sensitivity curve for LGWA at design sensitivity (grey curve), and with meteoroid background (red and blue curves). The contribution from meteoroids is identified by the horizontal dashed lines for the medium-noise and high-noise scenarios. In the low-noise scenario, the degradation of LGWA sensitivity is negligible.}
    \label{fig:psd}
\end{figure}

The background generated by meteoroids affects the overall LGWA sensitivity only in medium-noise and high-noise scenarios, while the low-noise scenario leads to no appreciable effects. This is highlighted in Fig.~\ref{fig:psd}, which compares the LGWA with or without meteoroid contribution. We see that small values of the surface shear modulus have a strong effect on the sensitivity, leveling the detection capability at $>0.2$ Hz. However, this effect is strongly reduced for medium noise, in which case, the net effect on LGWA is a small sensitivity reduction around $0.3-0.4$ Hz.

\begin{figure*}
    \centering
    \includegraphics[width=0.497\linewidth]{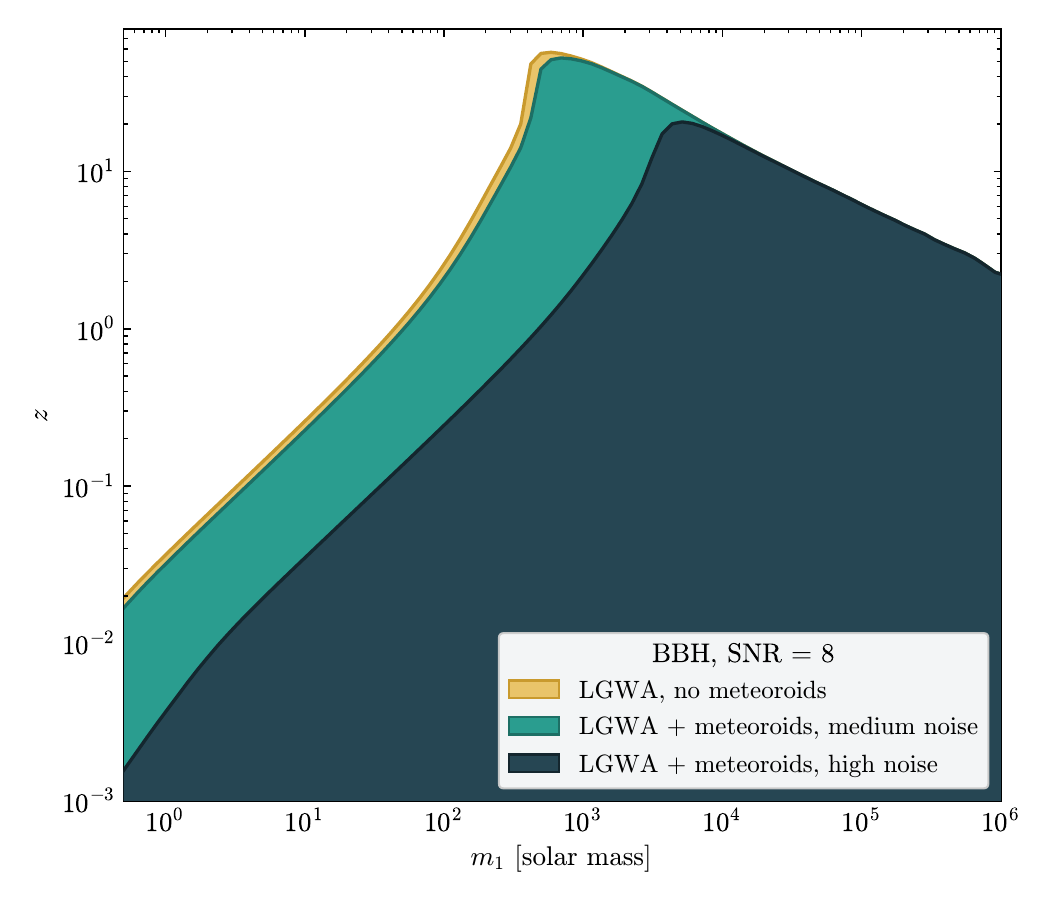}
    \includegraphics[width=0.497\linewidth]{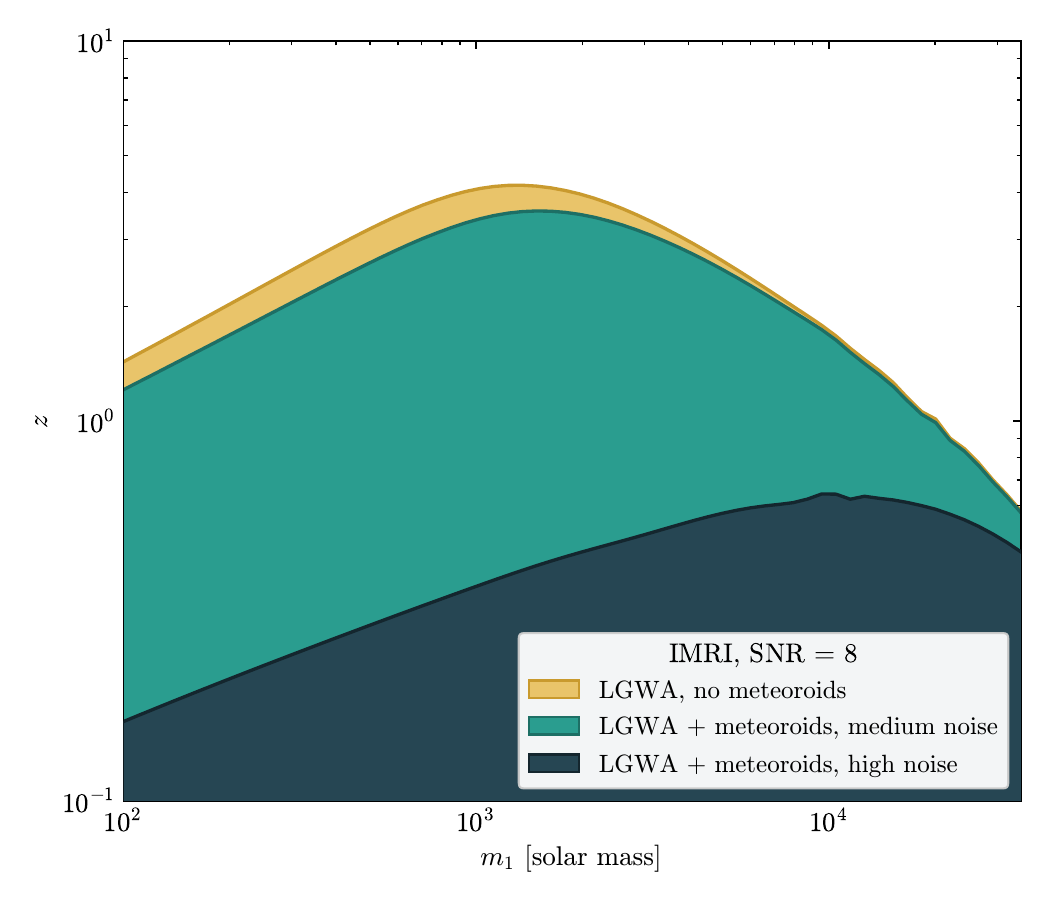}
    \caption{Horizon redshift for equal mass BBHs (left panel) and IMRIs (right panel), assuming an SNR threshold of 8 and the medium-noise and high-noise scenarios of Table \ref{tab:param}. For reference, the yellow shaded areas identify the horizon for LGWA excluding the meteoroids contribution. The x-axis corresponds to the mass of the primary component of the binary.}
    \label{fig:hor}
\end{figure*}

To quantify the effects of meteoroid impacts on LGWA science cases, we calculate the horizon redshift assuming the three adopted noise levels listed in Table~\ref{tab:param} and focusing on two different types of sources: intermediate-mass-ratio inspirals (IMRIs), binary systems characterized by a mass-ratio generally $\lesssim 0.01$ \citep[e.g.][]{2007CQGra..24R.113A}, and equal mass black hole binaries (BBHs). Using \textsc{GWFish}, a Fisher-matrix based code for fast SNR and parameter estimation \citep{2023A&C....4200671D}, we compute the maximum redshift at which these classes of GW sources could be seen with a threshold $\rm SNR \geq 8$, assuming the combination of extrinsic parameters that maximize the horizon. Fig.~\ref{fig:hor} shows the LGWA reach as a function of the mass of the primary (most massive) component in the binary, $m_1$, for the high-noise and medium-noise scenarios. In the plot of the IMRI detection horizon, the secondary mass is fixed at $m_2 = 40~M_\odot$, which means that we extend the typical range of IMRI mass ratios.

As expected, the most significant impact on the LGWA detection prospects arises from high-noise scenario. For equal-mass BBHs, this scenario significantly reduces the horizon for binaries with $m_1 < 5000~M_\odot$, while it does not affect detection of more massive component masses. For reference, the maximum redshift at which LGWA could observe a BBH with a component mass $m_1 = 700~M_\odot$ reduces from $z \sim 60$ to $z = 0.6-0.8$ in this scenario. The effect is even more evident for IMRIs. In this case, indeed, the horizon reduces from $z = (1-4)$ to $z < 0.7$ in the whole $m_1 = 10^2-4\times 10^4~M_\odot$ mass range. 

The medium-noise scenario has a much smaller effect on BBH and IMRI detection horizons. The horizon for equal-mass BBHs remains intact for $m_1 > 700~M_\odot$, and varies by a few $\%$ below this mass threshold. The horizon for IMRIs varies more evidently for $m_1 < 6\times 10^3~M_\odot$, but even in this case the redshift reduces by less than $20-50\%$.

Hence, considering reliable values for the effective surface stress, our analysis suggests that meteoroids will have a limited impact on the LGWA scientific targets.

\section{Discussion and conclusions}
\label{sec:discussion}

We have estimated the stationary seismic background produced by micro-meteoroid impacts on the Moon without computing the lunar Green's functions, by comparing the impact-induced surface pressure with the effective surface stress $\mu h$ through which a GW couples to an elastic body. In the three benchmark scenarios, the equivalent strain noise is $h_{\rm m}\approx1.6\times10^{-23}$, $3.3\times10^{-22}$ and $7.9\times10^{-21}\,\mathrm{Hz^{-1/2}}$ (low, medium, high; Table~\ref{tab:param}).

The result rests on several assumptions that we state explicitly. (i) The momentum transfer is $\alpha=1$, i.e. the full momentum of the impactor. The seismic efficiency $\varepsilon$ is interpreted as an output of the seismic source model and not an input (see Sec.~\ref{sec:param}). (ii) In a frequency-dependent model, the effective shear modulus increases toward lower frequencies, from $\approx0.5$\,GPa for the shallow layers sampled at the highest frequencies to $\gtrsim10$\,GPa at low frequencies. We bracket it by three constant values between $0.5$ and $10$\,GPa; an estimate at a depth of a few kilometers gives $\mu\sim26$\,GPa in the most sensitive part of the band, so these values are conservative there (Sec.~\ref{sec:param}). The pairing of $\mu$ with the noise level is a bracketing convention and not a physical correlation. Since $h_{\rm m}\propto1/\mu$, a constant $\mu=0.5$\,GPa overestimates the noise at lower frequencies, so the flat $h_{\rm m}$ is conservative in this case. Thin, soft surface layers of a few meters are almost transparent to the GW coupling at dHz and are therefore not included. (iii) The most massive impacts, which strike the Moon less often than once per time $T$, are treated as individually identifiable transients and notched, with $T=10^2$--$10^4$\,s. This depends on the duration over which individual massive impacts exceed the background, which should be confirmed with future realistic data \cite{2024LPICo3040.2354P,10.1093/nsr/nwad329}. (iv) The method yields the SNR of GW signal relative to the seismic background and not the seismic displacement spectrum itself, since the latter requires the Moon's Green's functions in the dHz band.
(v) The study does not take a possible anisotropic impact distribution into account. Models suggest that the impact rate is lower at the lunar poles \cite{Pokorny2019,Moorhead2020}, but there is no consensus about it yet. A reduced rate at the polar regions would reduce the seismic background in LGWA accordingly. (vi) Our traction-level estimate uses the globally averaged surface pressure as an approximation for the
global mean impact forcing, without resolving small-scale spatial perturbations. Local effects from nearby large impacts, the superposition of high-degree scattered waves, and differences between normal impact forcing and GW shear
coupling are therefore not captured.

Within these assumptions, the meteoroid background does not preclude the detection of intermediate-mass black-hole inspirals in the dHz band, but in the high-noise scenario it reduces the LGWA horizon by about an order of magnitude for binary black holes and intermediate-mass-ratio inspirals. Whether it limits the sensitivity of a given detector depends on its comparison with the instrumental noise (Sec.~\ref{sec:horizon}). Ultimately, verifying the simplifying assumptions of this traction-level
framework, and advancing to a spatially (and temporally) resolved displacement noise model, will require both multiscale numerical simulations of impact-generated wavefield in a realistic, heterogeneous structure, and future in situ lunar seismic observations.

\begin{acknowledgments}
We thank Xian Chen, Lei Zhang, Wenzhe Fa, and Lars Andersson for helpful discussions. This work is supported by the National Key Research and Development Program of China (Grant No.~2024YFC2207300) and the Italian Space Agency (ASI) under Grant No.~2025-29-HH.0. 

MAS acknowledges funding from the European Union’s Horizon 2020 research and innovation programme under the Marie Skłodowska-Curie grant agreement No.~101025436 (project GRACE-BH), the MERAC Foundation through the 2023 MERAC prize, and the EMMETT project funded by INAF PRORIS initiative (Grant Agreement No.~C63C24001630005). MAS acknowledges the ACME project, which has received funding from the European Union's Horizon Europe Research and Innovation programme under Grant Agreement No.~101131928.

Tomislav Andric has been funded by the European Union – NextGenerationEU under the Italian Ministry of University and Research (MUR) "Decreto per l’assunzione di ricercatori internazionali post-dottorato PNRR - Missione 4 "Istruzione e Ricerca "Componente 2 "Dalla Ricerca all'Impresa" - Investimento 1.2 “Finanziamento di progetti presentati da giovani ricercatori” - CUP D13C25000710001.

During the preparation of this work, the authors used AI tools Kimi K3, Claude (Anthropic) Sonnet 5.5, Gemini 4 Argon to assist with organizing data extracted from published literature, preparing summary figures based on these data, polishing the manuscript text, and conducting exploratory discussions of scientific topics across a broad range of fields. The authors directed these tools with task-specific instructions, reviewed and verified all AI-generated content, and made corrections where necessary. The authors take full responsibility for the content of this paper.
\end{acknowledgments}

\vspace{1em}
J. Harms and H. Yan developed the theoretical framework of this work. H. Yan and T. Andric compiled observational and statistical material from the literature on meteoroid impacts and prepared the associated figures. H. Yan was responsible for Figs.~\ref{fig:massflux}-\ref{fig:grun_m3} and wrote Appendix A; T. Andric was responsible for Figs.~\ref{fig:epsalpha}-\ref{fig:tauvsmomentum}. H. Yan and T. Andric jointly analyzed the seismic efficiency, momentum transfer, and source duration, defined the benchmark scenarios, and calculated the equivalent strain amplitude spectral density $h_{\rm m}$. M. Arca Sedda was responsible for the analysis of the LGWA detection horizon, including the calculations and the preparation of Figs.~\ref{fig:psd}-\ref{fig:hor}. All authors contributed to the interpretation, writing, and editing of the manuscript.

\clearpage

\appendix
\section{Angular decomposition of the impact forcing and the role of the area $A$}
\label{app:angular}

The equivalent pressure of the main text, $p(t)\equiv\mathcal{F}(t)/A$
with $A=4\pi R^2$, is the surface average of the impact traction. In
this Appendix we (i) show that this definition is the global-average component of
a well-defined angular decomposition of the forcing, so that the total
surface area is the only value of $A$ with a definite
meaning; (ii) compute the power spectrum of each angular multipole
including the corrections due to the finite size of the impact region;
(iii) and describe which additional inputs would be required to convert the forcing spectrum into a displacement noise level at a given
surface point. We use two-sided PSDs throughout this Appendix; the
conversion to the one-sided convention of the main text is
$S^{(1)}(f)=2\,S^{(2)}(2\pi f)$ for $f>0$. Spherical-harmonic indices
are denoted $(\ell,\nu)$ to avoid confusion with the impactor mass $m$.

\subsection{Traction field and multipole moments}

Under assumptions (i)--(iv) of Sec.~\ref{sec:theo}, the normal
traction exerted on the surface by all impacts is
\begin{equation}
  p(\hat{\mathbf{n}},t)=\frac{1}{R^{2}}\sum_{k}
  f(t-t_k;m_k)\,\delta^{2}(\hat{\mathbf{n}}-\hat{\mathbf{n}}_k)~,
  \label{eq:traction}
\end{equation}
where $\hat{\mathbf n}$ labels the surface point, $\delta^2$ is the
Dirac delta on the unit sphere, and the single-impact force history is
normalized to the effective impulse, $\int f(t;m)\,\mathrm{d}t=J(m)=\alpha mv$
[Eq.~\eqref{eq:impulse}]. The prefactor $R^{-2}$ makes $p$ a pressure,
with $\int p\,R^{2}\mathrm{d}\Omega=\sum_k f(t-t_k;m_k)\equiv
\mathcal{F}(t)$. Expanding
$p(\hat{\mathbf n},t)=\sum_{\ell\nu}p_{\ell\nu}(t)\,
Y_{\ell\nu}(\hat{\mathbf n})$, the multipole moments are
\begin{equation}
  p_{\ell\nu}(t)=\frac{1}{R^{2}}\sum_{k}f(t-t_k;m_k)\,
  Y_{\ell\nu}^{*}(\hat{\mathbf n}_k).
  \label{eq:plm}
\end{equation}
The monopole moment is $p_{00}=\mathcal{F}/(\sqrt{4\pi}R^{2})$, and the
surface-averaged traction is
\begin{equation}
  \bar p(t)\equiv\frac{1}{4\pi}\int p\,\mathrm{d}\Omega
  =\frac{p_{00}}{\sqrt{4\pi}}=\frac{\mathcal{F}(t)}{A}~.
  \label{eq:monopole}
\end{equation}
Dividing by the total area is therefore not an additional assumption
but the algebraic form of projecting the forcing onto its monopole:
replacing $A$ by an arbitrarily smaller area produces a quantity that is not equal
to any definable component of the traction field. All scale-dependent
information resides in the $\ell\geq1$ moments.

\subsection{Spectrum per multipole}

Impacts arrive at the rate density $\mathrm{d}\lambda=A\,n(m)\,
\mathrm{d}m$, with sites uniformly distributed, so that
$\langle|Y_{\ell\nu}(\hat{\mathbf n}_k)|^{2}\rangle=
(4\pi)^{-1}\int|Y_{\ell\nu}|^{2}\mathrm{d}\Omega=1/(4\pi)$. Applying
Campbell's theorem to Eq.~\eqref{eq:plm}, exactly as in the derivation
of the force spectrum in Sec.~\ref{sec:theo}, gives the two-sided
PSD of every moment (we drop the superscript (2) for brevity),
\begin{align}
  S_{p_{\ell\nu}}(\omega)&=\frac{A}{4\pi R^{4}}\int_{0}^{m_{\rm max}}
  n(m)\,\alpha^2 m^{2}v^{2}\,W(\omega\tau)\,\mathrm{d}m
  \nonumber\\ &=\frac{S_{\mathcal{F}}(\omega)}{4\pi R^{4}}~,
  \label{eq:Slm}
\end{align}
independent of $\ell$ and of $\nu$: a point force is white in angular
degree. For $\ell=0$, Eqs.~\eqref{eq:monopole} and \eqref{eq:Slm}
return $S_{\bar p}=S_{p_{00}}/(4\pi)=S_{\mathcal{F}}/A^{2}$, the
monopole spectrum of the main text. The power contained in degree
$\ell$ is $(2\ell+1)\,S_{\mathcal{F}}/(4\pi R^{4})$, so the total power
$\sum_{\ell\nu}S_{p_{\ell\nu}}$ grows quadratically with the largest
retained degree; this ultraviolet divergence is an artifact of the
point-source idealization and is removed by the finite extent of the
impact region, as shown below. Since the same mass integral enters
every multipole, the caveat of the main text concerning the dominance
of the massive end of the flux applies equally to all degrees.

\subsection{Finite extent of the impact region}

A real impact deposits its momentum over a finite region, which we
model as a uniform circular cap of angular radius
$\theta_c=r_c/R$, where $r_c$ is the characteristic linear size of the
momentum-coupling region (of order the crater radius). 
Explicitly, the delta function in Eq.~\eqref{eq:traction} is replaced
by
\begin{equation}
  b(\Delta)=\frac{\Theta(\theta_c-\Delta)}
  {2\pi(1-\cos\theta_c)}~,\quad \int b\,\mathrm{d}\Omega=1~,
  \label{eq:tophat}
\end{equation}
where $\Delta$ is the angular distance from the impact point and
$\Theta$ is the Heaviside function. Expanding this axisymmetric
profile as $b(\Delta)=\sum_\ell \frac{2\ell+1}{4\pi}\,b_\ell\,
P_\ell(\cos\Delta)$, and using the standard integral
$\int_x^1 P_\ell(x')\,\mathrm{d}x'=[P_{\ell-1}(x)-P_{\ell+1}(x)]/
(2\ell+1)$ for $\ell\geq1$, gives
\begin{align} b_\ell &=2\pi\!\int_0^{\theta_c}\!b(\Delta)P_\ell(\cos\Delta)
  \sin\Delta\,\mathrm{d}\Delta
  \nonumber \\ &=\frac{P_{\ell-1}(\cos\theta_c)-P_{\ell+1}(\cos\theta_c)}
  {(2\ell+1)(1-\cos\theta_c)}~,\quad \ell\geq1 ~,
  \label{eq:blexact}
\end{align}
while $b_0=1$ by normalization (hence Eq.~\ref{eq:monopole} is
unchanged). By the spherical-harmonic addition
theorem, the multipole coefficients of a cap centered at
$\hat{\mathbf n}_k$ are $b_\ell\,Y_{\ell\nu}^{*}(\hat{\mathbf n}_k)$:
each factor $Y_{\ell\nu}^{*}$ in Eq.~\eqref{eq:plm} is simply
multiplied by $b_\ell$, and the PSD by $b_\ell^2$. For
$\theta_c\ll1$, $\ell\gg1$ at fixed $(\ell+\tfrac12)\theta_c$, the
Mehler--Heine asymptotic $P_\ell(\cos\theta)\simeq
J_0\!\left[(\ell+\tfrac12)\theta\right]$, together with
$\int xJ_0(x)\,\mathrm{d}x=xJ_1(x)$, reduces Eq.~\eqref{eq:blexact} to
\begin{equation}
  b_\ell\simeq\frac{2J_1\!\left[(\ell+\tfrac12)\theta_c\right]}
  {(\ell+\tfrac12)\theta_c}~.
  \label{eq:blj1}
\end{equation}
Because $r_c$ and $\tau$ depend on the impactor mass in principle, both windows
belong inside the mass integral, and Eq.~\eqref{eq:Slm} is generalized
to
\begin{equation}
  S_{p_{\ell\nu}}(\omega)=\frac{A}{4\pi R^{4}}\int_{0}^{m_{\rm max}}
  n(m)\,\alpha^2 m^{2}v^{2}\,W\!\big(\omega\tau\big)\,
  b_\ell^{2}\!\big(r_c\big)\,\mathrm{d}m~.
  \label{eq:full}
\end{equation}
The spectrum remains white for $\ell\,\theta_c\ll1$ and is strongly
suppressed above $\ell\sim\theta_c^{-1}=R/r_c$ (the first zero of
$b_\ell$ occurs at $(\ell+\tfrac12)\theta_c\simeq3.83$, and the
envelope of $b_\ell^{2}$ falls as $\ell^{-3}$). For orientation, we estimate $r_c$ from impact-crater scaling. For
craters large enough that material strength is negligible against
gravity (the gravity regime), the crater size follows from balancing
the impact energy against the gravitational work of excavation:
displacing a mass $\sim\rho r_c^3$ over a height $\sim r_c$ requires an
energy $\sim\rho g r_c^4$, and equating this with a fixed fraction of
$E=\tfrac12 mv^2$ gives
\begin{equation}
  r_c\sim\left(\frac{E}{\rho g}\right)^{1/4}~.
  \label{eq:craterscaling}
\end{equation}
This is the familiar energy scaling of gravity-regime cratering; more
complete treatments based on dimensional analysis give a
slightly shallower exponent together with empirical coefficients
\citep{SchmidtHousen1987,Holsapple1993,Melosh1989}, none of which
matters at the order-of-magnitude level needed here. With
$\rho\sim2.5\times10^{3}$~kg\,m$^{-3}$ and $g=1.62$~m\,s$^{-2}$,
Eq.~\eqref{eq:craterscaling} gives $r_c$ of order meters for kilogram
impactors and of order $10^{2}$~m even for $m\sim10^{3}$~kg at
$v\sim20$~km\,s$^{-1}$, i.e.\ $\theta_c\lesssim6\times10^{-5}$; the
forcing spectrum is then white up to $\ell\sim10^{4}$. Only very large impacts, which are too rare to
belong to a stationary background, could violate this condition.

One clarification on the temporal window is in order.
$W(\omega\tau)$ is a filter in \emph{frequency}, not in degree: in the
forcing spectrum at fixed $\omega$ it enters only through the
combination $\omega\tau$. It acquires an effective $\ell$-dependence
only when one asks for the resonant excitation of a particular elastic
mode of degree $\ell$, whose eigenfrequency is $\omega_\ell\simeq
v_s\ell/R$; the excitation of that mode then carries the factor
$W(v_s\ell\tau/R)$. For the impactor masses relevant here,
$\tau\lesssim0.25$~s, so this factor remains of order unity below about 1~Hz.

\subsection{Relation to the displacement response}

Eqs.~\eqref{eq:Slm}--\eqref{eq:full} characterize the forcing
only. The displacement at a surface point is the forcing convolved with
the Moon's elastic Green's function, and two key features of that
convolution introduce parameters not contained in our model.

First, a seismic surface wave of angular frequency $\omega$ and wave (phase) velocity $v_{\text{ph}}$ has wavelength $\lambda=2\pi v_{\text{ph}}/\omega$; on a sphere of radius $R$, a disturbance of wavelength $\lambda$ corresponds to angular degree
\begin{equation}
  \ell\simeq\frac{2\pi R}{\lambda}=\frac{\omega R}{v_{\text{ph}}}~,
  \label{eq:jeans}
\end{equation}
the asymptotic Jeans relation. In the decihertz band, the relevant phase velocities range from a few
km\,s$^{-1}$ for waves in the crust down to a few hundred m\,s$^{-1}$
for waves in the shallow, fractured near-surface layer, so that
$\lambda$ ranges from a few tens of kilometers to a few hundred meters
and the responding degrees from $\ell\sim10^{3}$ to
$\ell\sim10^{4}$--$10^{5}$. For the largest impactors contributing to
the mass integral ($m\sim10^{3}$~g, $r_c\sim10$~m), the source
cutoff $\ell\sim R/r_c\sim10^{5}$ then becomes comparable to the
responding degrees: the waves begin to resolve the finite size of the
source, and the decihertz coupling of such events is suppressed by the
factor $b_\ell^2$ in Eq.~\eqref{eq:full}. Moreover, these large impacts
are individually rare, so that the ensemble average is not
representative of any finite observing interval; their decihertz noise should therefore be
treated as contributions from discrete events rather than as a
stationary background.

Second, the
amplitude of a surface wave decreases with epicentral angle $\Delta$ as
$[R\sin\Delta]^{-1/2}$ by geometric spreading (the wavefront
circumference is $2\pi R\sin\Delta$), multiplied by the intrinsic
attenuation factor $\exp[-\omega R\Delta/(2v_{\text{ph}}Q)]$, with $Q$ the quality
factor. The displacement PSD at any surface point is the Poisson
average of the squared response over random impact sites, an integral
over $\Delta$ weighted by these factors, and therefore depends
explicitly on $v_{\text{ph}}$, on $Q$, and, through the Green's function, on the whole elastic and density structure of the Moon. Most of these inputs are not contained
in our meteoroid noise model.

\subsection{Summary}

(i)~The area entering the equivalent pressure is fixed at
$A=4\pi R^{2}$ by the definition of $p(t)$ as the surface-averaged
traction; no smaller area corresponds to the same global average. (ii)~The angular content of the forcing is computable from the
flux alone: it is white in degree [Eq.~\eqref{eq:Slm}], with calculable
finite-source corrections [Eq.~\eqref{eq:full}] that remain negligible up to $\ell \sim 10^4$, becoming relevant only for the largest impactors at the highest responding degrees in the shallow regolith. (iii)~The equivalent pressure spectrum $S_p$
is a forcing-level quantity; converting it into a displacement noise
level requires the lunar elastic parameters $v_{\text{ph}}$, $Q$, and other elastic
structure, which lie outside the inputs of our model.

\bibliographystyle{apsrev}
\bibliography{references}

\end{document}